# LLM-Codec: Energy-Aware Hardware IP for High-Throughput LLM KV Cache Quantization

Miao Sun[†,‡], Umit Yusuf Ogras[§], Partha Pratim Pande[†]

[†] School of EECS Washington State University, Pullman, USA [‡] The Department of Electronic Science and Technology, Tongji University, Shanghai, China [§]The Department of Electrical and Computer Engineering, University of Wisconsin-Madison, Madison, WI, USA

***Abstract*— Long-context LLM inference is increasingly constrained by KV cache movement. GPU-based quantization reduces the data movement cost, but it also introduces substantial processing overhead. In this paper, we present the design and performance evaluation of LLM-Codec, a hardware IP that combines randomized Hadamard transformation with a heterogeneous primary-residual quantization datapath to reduce KV cache traffic. We conduct an energy-aware design-space exploration by considering Hadamard rotation rounds, arithmetic precision, and codebook parameters to trade off quantization error against RTL-level power, performance and area (PPA). End-to-end evaluation shows that, under the selected configuration, LLM-Codec delivers up to 3.23× and 2.46× faster decoding while reducing energy consumption by up to 55.0% and 46.6% over the BF16 baseline on NVIDIA H100 SXM and TPU v4, respectively, with negligible accuracy degradations.**

## I. INTRODUCTION

Modern Large Language Models (LLMs), including GPT, Llama, DeepSeek, and Qwen, increasingly support long-context inference for conversation, document understanding, and reasoning [1,2,3,4]. The KV cache stores previously computed keys and values to avoid redundant computation during autoregressive decoding. Unlike fixed model weights, the KV cache size grows linearly with context length and batch size [5]. Moreover, each new query accesses all preceding cached entries, increasing data movement. Consequently, autoregressive decoding becomes increasingly constrained by memory capacity and bandwidth as context length and batch size grow, with KV cache traffic limiting GPU utilization, inference latency, and token-generation throughput [6].

To alleviate the growing KV cache size and bandwidth demands, recent studies compress cached keys and values to 2-4 bits using asymmetric scaling, non-uniform quantization, outlier isolation, vector transformation, and low-bit codebooks [7,8,9]. Among them, TurboQuant [11] applies a randomized Hadamard transform to regularize the input distribution, followed by a mean-squared-error (MSE) oriented primary quantizer and a low-bit residual correction stage to preserve inner-product accuracy. This transform-quantize-residual pipeline achieves high compression and competitive model-level accuracy at extremely low precision [11,12,13,14]. However, a high KV cache compression ratio does not automatically translate into lower end-to-end latency or higher throughput due to additional compute steps like online transformation, normalization, codebook search, residual processing, and reconstruction [16]. Moreover, intermediate data movement introduces timing overhead during inference [16,17].

This work was supported by the US National Science Foundation (NSF) grant CSR-2308530, the Army Research Office under grant ARO-W911NF-24-1-0240 and the U.S. Department of Energy, Office of Science, Advanced Scientific Computing Research program under project 84245-Democratization of Co-design for Energy-Efficient Heterogeneous Computing (DeCoDe) at Pacific Northwest National Laboratory (PNNL). PNNL is a multi-program national laboratory operated for the U.S. Department of Energy (DOE) by Battelle Memorial Institute under Contract No. DE-AC05-76RL01830.

Umit Y. Ogras is also **affiliated** with the Samsung Austin Research and Development Center and Advanced Computing Laboratory (SARC/ACL), Austin, TX 78746 USA.

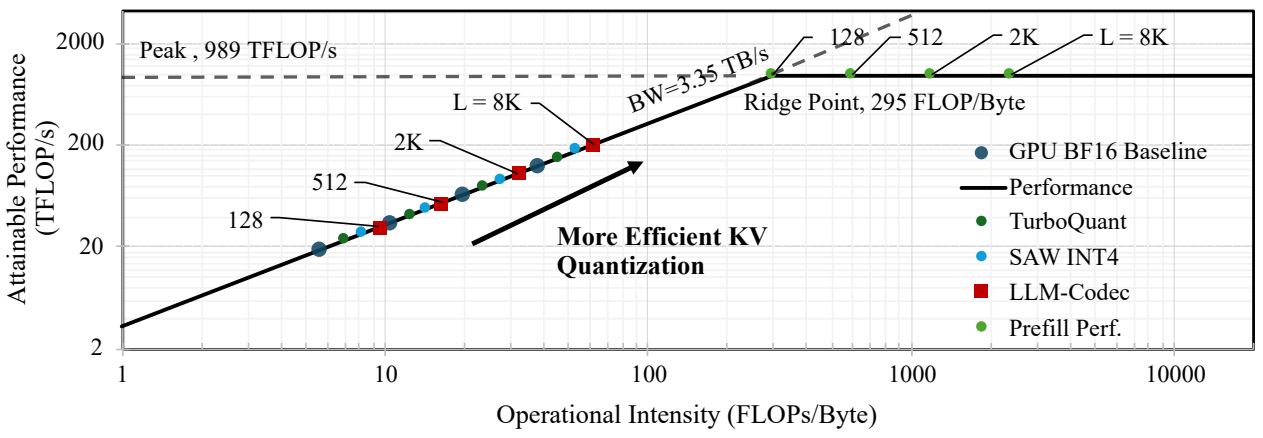

Fig. 1 Roofline analysis of decode and prefill across sequence lengths L = 128 to 8K, on GPU H100, comparing operational intensity under the GPU BF16 baseline, TurboQuant (GPU quantization by naive implementation), SAW-INT4 (GPU quantization by Matrix Fusion), and LLM-Codec.

GPU-based KV cache quantization introduces additional computation and data movement penalties for transformation, normalization, residual correction, and bit packing, while separate GPU kernels further incur intermediate storage and synchronization overheads. Although kernel fusion can reduce these costs, its effectiveness depends on the quantization format and attention-kernel integration [17, 18,19,20,21,22]. A recent vLLM study found that TurboQuant increased inference latency by 10-68% relative to BF16 and achieved only 66-80% of BF16 throughput on the evaluated Qwen and Llama models [20]. Hence, KV traffic savings must exceed the online quantization overhead to deliver end-to-end speedup.

Power-delivery constraints also affect ML accelerator efficiency [25]. Directly mapping a transform-quantize-residual pipeline to hardware also introduces considerable computation and storage overhead. Rotation, normalization, codebook search, and residual correction require multipliers, shifters, comparators, and intermediate buffers [21,22]. Moreover, provisioning every operation for maximum precision overdesigns stages whose operands exhibit smaller dynamic ranges, a limitation previously identified in precision-adaptive accelerators [28]. Specialized KV cache hardware can reduce this overhead, but its processing throughput must match the KV cache data rate [29]. Otherwise, quantization stalls offset the saved memory traffic, preventing quantization from producing end-to-end performance gains.

The decode phase remains memory-bound while prefill is compute-bound, as illustrated by the Roofline model [30] in Fig.1. Quantization can improve the performance in the decode phase by decreasing memory traffic. However, naive GPU-based quantization yields limited benefit, as its compute overhead offsets the memory savings. To address this

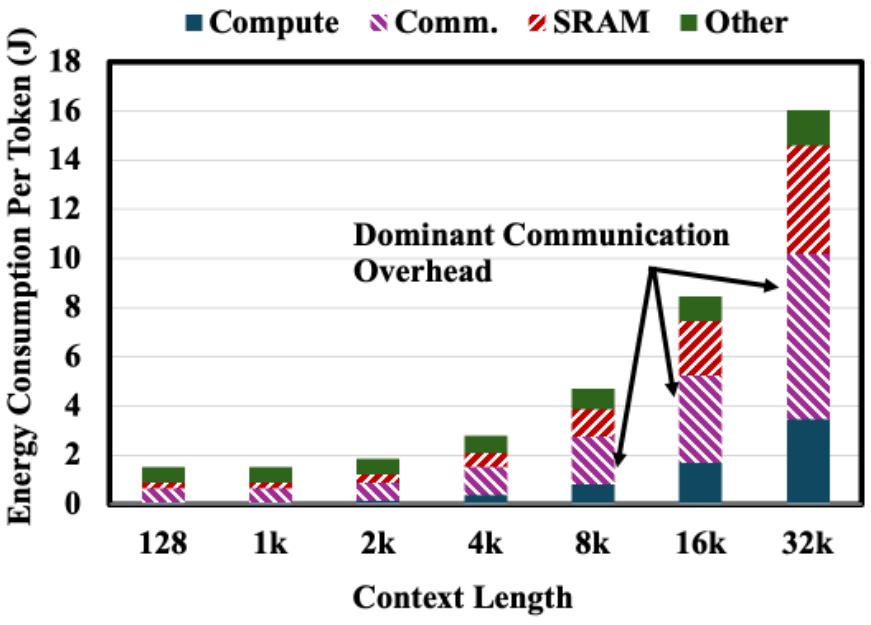

(a)

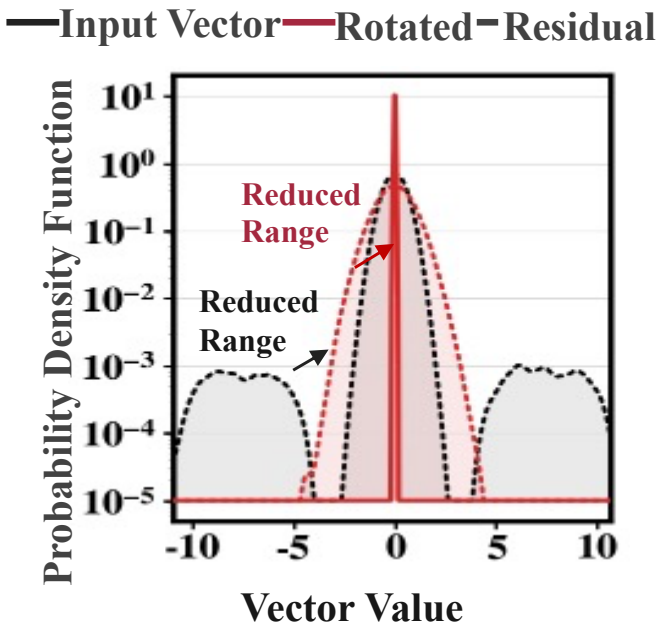

(b)

**K/V Outlier Statistics in Qwen3.5:** $|x_i-\mu|>4\sigma$

| Layer–Head | K | V |
| --- | --- | --- |
| L47–H0 | **543** | 157 |
| L47–H2 | **412** | 275 |
| L31–H0 | **379** | 142 |
| L31–H2 | **383** | 185 |
| L47–H1 | **350** | 212 |

**K/V Outlier Counts in Representative Layers**

(c)

Fig.2 Motivations for LLM-Codec: (a) increasing KV-cache communication energy, (b) operand range reduction, and (c) asymmetric K/V quantization sensitivity.

limitation, we propose LLM-Codec, an energy-aware hardware IP for online KV cache quantization and dequantization. LLM-Codec combines a configurable rotation engine, precision-specialized codec units, and fused residual extraction within a fully pipelined, no-stall dataflow. It sustains the KV cache quantization rate and overlaps codec processing with cache data movement to minimize latency. LLM-Codec tailors the data precision of each quantization stage through design space exploration. As a result, it achieves a superior computation-memory trade-off without the storage overhead of a uniform-precision datapath. The main contributions are summarized as follows:

- We develop an energy-aware design-space exploration framework that searches Hadamard rounds, arithmetic precisions, and codebook sizes using quantization error, RTL PPA, and system-level energy.
- We combine multiplier-free stacked Hadamard rotations with a decoupled primary-residual architecture. Independently tailored quantization precisions and codebooks reduce hardware cost, while processing overlaps across vectors to preserve throughput.
- We implement LLM-Codec as a plug-and-play RTL IP and evaluate its PPA in GlobalFoundries (GF) 22-nm technology. At an 8K-token context length, it achieves up to 3.23× and 2.46× decode speedups over BF16 on H100 SXM and TPU v4, respectively, with negligible MiniLongBench accuracy degradation for Qwen3.5-27B and Llama-3.1-8B.

## II. Related Work

KV cache quantization is primarily implemented either in software on general-purpose LLM-serving platforms or using dedicated hardware accelerators. In this section, we review these two approaches, focusing on algorithmic accuracy and implementation efficiency, respectively.

### *A. GPU-Based KV Cache Quantization*

**Mixed-precision quantization.** KIVI, KVQuant, MiKV, and ZipCache apply per-channel, per-token, or saliency-aware quantization and retain sensitive entries at higher precision [8,9,10,31,32]. These formats require online statistics, multiple scale factors, precision-dependent routing, and irregular packing, which increase online processing and metadata movement while complicating coalesced GPU memory access. Even hardware-native uniform FP8 does not guarantee proportional GPU speedup. For models with sliding-window attention, FP8 halves KV cache capacity but retains 96% of the BF16 inter-token-latency slope, indicating that its bandwidth savings fail to deliver a proportional reduction in decode latency [33].

**Vector and residual-compensated quantization.** GEAR, residual vector quantization, Coupled Quantization, QJL, and TurboQuant preserve low-bit accuracy by encoding vector structure or correcting primary quantization errors [34,15,35,36,11]. Their vector- or block-wise encoding reduces element-level outlier classification and data precision-dependent routing. However, transformation, reconstruction, and residual correction introduce additional GPU operations and intermediate data movement. Consequently, the performance benefit of reduced KV traffic is offset by the additional on-chip processing overhead [20].

### *B. Hardware Acceleration for KV Cache Quantization*

**Outlier-aware and pruning-based hardware.** Oaken separates inliers and outliers into dedicated dense and sparse paths, with its quantization and dequantization engines occupying a non-trivial 8.21% of the compute-core area [29]. Titanus combines pruning with hierarchical mixed-precision quantization and layer-specific configurations [37]. However, outlier separation duplicates processing paths, while workload-dependent pruning requires additional metadata and introduces accuracy degradation.

**Vector-Compression Hardware for LLMs.** LEXI uses lossless exponent coding to reduce inter-chiplet LLM communication [38]. LLM.265 maps KV tensors onto H.264/H.265 hardware and exploits intra- and inter-tensor prediction for efficient compression [39]. KV Codec similarly reuses GPU native video codecs with codec-friendly tensor layouts for remote KV cache reuse [40]. The latter two rely on fixed video codec datapaths and all these methods leave the operand-level precision and PPA optimization of online KV compression unexplored.

Existing methods reduce KV cache traffic at the cost of additional GPU processing or hardware complexity. Efficient online quantization requires low-cost processing that delivers latency and energy savings while preserving model accuracy.

## III. Design Motivation and Overview

In this section, we identify the key inefficiencies in LLM KV cache quantization. As shown in Fig. 2, (1) KV cache communication dominates the energy consumption, (2) reduced operand ranges make uniform-BF16 processing unnecessarily costly, and (3) unequal K/V outlier counts challenge a uniform quantization configuration. These observations guide the design of LLM-Codec.

### *A. KV cache Energy Consumption*

Both KV cache communication and computation energy increase with context length, with KV cache communication dominating under long-context workloads, as shown in Fig. 2(a). This makes KV cache communication a key energy bottleneck, motivating a design-space exploration that jointly considers quantization cost and KV cache traffic.

### *B. Operand Ranges and KV Outlier Asymmetry*

Fig. 2(b) illustrates the reduction in operand range through rotation and quantization processing. This motivates selecting the number of stacked Hadamard rotation rounds to balance range reduction against hardware cost, together with customized quantization operand representations subject to quantization-error constraints. As shown in Fig. 2(c), representative attention heads exhibit substantially higher outlier counts in keys than in values, revealing distinct numerical characteristics and quantization sensitivities between the K and V caches. This asymmetry motivates a decoupled KV datapath with independently configurable precisions to meet their different accuracy requirements.

### *C. Overview of LLM-Codec*

In this work, we address the challenges posed by three motivations through energy-aware design-time optimization (**Section IV-A**). Motivated by the operand-range reduction in Fig. 2(b), LLM-Codec selects the number of stacked Hadamard rotation rounds to balance quantization error and hardware cost and tailors exponent and mantissa widths in subsequent vector quantization stages to reduce computation energy **(Section IV-B).** To accommodate the different K/V outlier characteristics in Fig. 2(c), we further design decoupled primary/residual pipelines for the K and V caches to satisfy their different quantization accuracy requirements while maintaining low latency (**Section IV-C)**.

## IV. LLM-CODEC ARCHITECTURE

This section presents the architecture and hardware implementation of LLM-Codec. As shown in Fig. 3, we first introduce an energy-aware design framework that jointly explores quantization quality and hardware cost to determine the architecture configuration. We then describe the system-level integration of LLM-Codec into GPU and TPU memory paths in Fig. 4, followed by the detailed hardware microarchitecture of the selected configuration in Fig. 5.

### *A. Definition and LLM-Codec Overview*

**Parameterized Design Space.** LLM-Codec is defined by the design space $\Theta = \{M_p, C_p, M_r, C_r, D, R\}$, where each unique combination of these parameters represents one hardware configuration $\theta \in \Theta$, as illustrated in Fig. 3. The parameters $M_p$ and $M_r$ specify the arithmetic mantissa precisions of the primary and residual paths, while $C_p$ and $C_r$ determine their quantization bitwidths and codebook sizes. $D$ defines the input vector size and Hadamard-transform dimension, and $R$ specifies the number of randomized Hadamard transformation rounds. These parameters jointly influence quantization accuracy, latency, area, and energy.

**Vector-Level Quantization Screening.** For a fixed $D$, we sweep $R$ from 1 to 5 to cover meaningful accuracy gains within a practical area range. Similarly, $M_p$ and $M_r$ are varied from 1 to 7 to cover the BF16 mantissa range. Finally, we vary $C_p$ and $C_r$ from 1 to 7 to cover practical hardware-supported codebook sizes. All these variations together produce 12,005 candidate configurations. Evaluating all candidates through RTL synthesis, and system simulation is therefore prohibitively expensive. The first DSE stage measures the vector-level quantization error $\varepsilon(\theta)$ of each candidate using 200 K/V vectors sampled at each selected layer, head, and token position from actual KV caches generated during inference. Configurations exceeding the error threshold are removed before RTL synthesis. The remaining candidates are synthesized to obtain their area $A(\theta)$, and designs exceeding the area constraint are discarded. Dominated configurations are subsequently removed according to $\varepsilon(\theta)$ and $A(\theta)$, producing the Pareto set $P_\Theta$ for system-level evaluation.

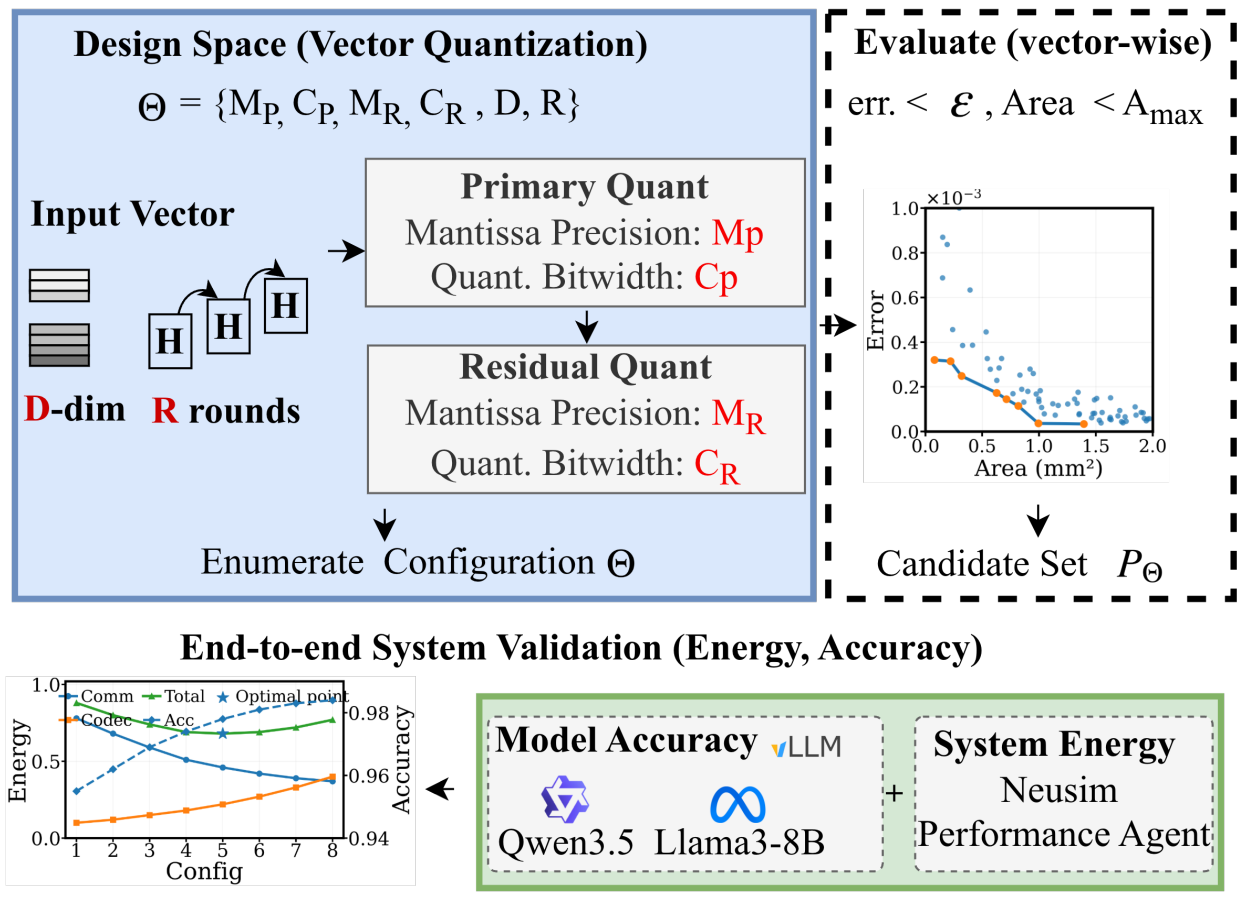

Fig. 3 Energy-aware optimization framework for LLM-Codec.

**System-Level Performance Validation.** Each candidate $\theta$ in $P_\Theta$ is evaluated using vLLM for model accuracy $Acc(\theta)$. Codec latency and energy are measured through RTL synthesis using the GF 22 nm library. NeuSim is used to determine the overall system-level latency and energy. A Python-based performance parser extracts the RTL results and integrates them into NeuSim to determine the final configuration $\theta^*$, defined as the configuration that minimizes system-level energy and latency while satisfying the accuracy and hardware constraints. Section IV-B presents the architecture corresponding to $\theta^*$, while Section IV-C analyzes its latency, power, and energy performance.

### *B. LLM-Codec Quantization Architecture*

Figure 4 presents the system-level integration of LLM-Codec into the GPU [41] and TPU [42] KV cache memory paths. LLM-Codec is deployed as a hardware IP between the on-chip memory hierarchy and the HBM-facing data fabric. The encoder compresses newly generated K/V vectors before they are written to HBM or transferred over NVLink/ICI, while the decoder reconstructs cached vectors before attention computation. Non-KV transactions bypass the codec. Fig. 5 presents the detailed microarchitecture as a ten-module workflow: Modules 1-6 implement KV encoding and packing, whereas Modules 7-10 perform unpacking, dual-codebook reconstruction, and the inverse Hadamard transform. The zoomed views labeled (i)-(iii) further highlight the three key architectural optimizations. All hardware parameters are selected at design time using the DSE described above.

**Multi-Round Hadamard Rotation for Outlier Suppression.** In the left workflow of Fig. 5, Module 2 applies the forward Hadamard rotation, while Module 9 performs the corresponding inverse operation. The zoomed view (i) expands these two modules and shows ($R$) successive ($D$)- dimensional Hadamard rotations. Each rotation uses a regular butterfly network consisting only of sign inversion and addition/subtraction, thereby avoiding costly multipliers. Repeated rotations redistribute concentrated outlier energy across vector coordinates and produce a more quantization-friendly distribution [23,24,26,27,43,44]. During decoding, the inverse transforms are applied in reverse round order. Compared with dense BF16 random rotations, the multiplier-free Hadamard implementation substantially reduces hardware area. The number of rounds ($R$) provides a tunable trade-off: additional rounds improve outlier suppression and reduce quantization loss but increase hardware and latency overhead. Therefore, ($R$) is selected at design time through the DSE as per the required accuracy-hardware-cost trade-off.

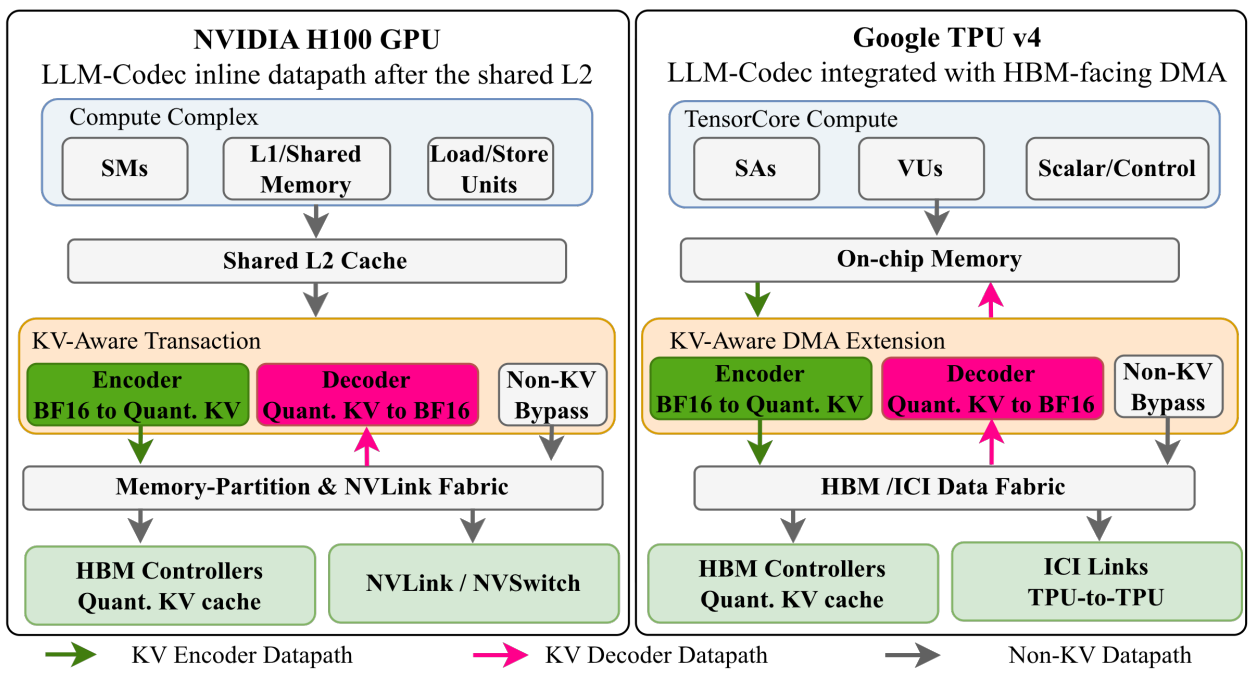

Fig. 4 Integration of LLM-Codec into GPU and TPU architectures.

**Energy-Guided Operand Precision Specialization.** In the left workflow, Modules 3 and 5 perform primary quantization, optional residual quantization, and Lloyd-Max nearest-centroid search [45,46]. The blocks in zoomed view (ii) further detail the precision specialization applied to the primary and residual operands, respectively. Rather than uniformly retaining BF16 precision, Module 3 internally derives the normalization scale and truncates the normalized operand according to its measured distribution. The exponent is represented using a fixed 3-bit format, while the primary mantissa width ($M_P$) is selected at design time. Module 4 processes the narrower-range residual using an independently selected mantissa width ($M_R$), without requiring another range scan. Module 5 performs the Lloyd-Max nearest-centroid search for both paths using their respective ($C_P$)- and ($C_R$)-entry codebooks and returns the minimum-distance indices. This specialization reduces arithmetic width, intermediate storage, and search complexity while preserving the precision required by each operand class.

**Residual Correction via Decoupled Codebooks.** In the left workflow, Modules 3 and 5 form independent primary and residual paths, with the dashed connection indicating that residual correction is optional. When enabled, the residual path is independently pipelined and does not increase the primary-path initiation interval. When disabled, Module 5 is bypassed, and Module 6 packs only the primary index and associated metadata. Zoomed view (iii) details the two codebook LUTs in Module 8, which retrieve the primary and residual coefficients concurrently for reconstruction. After Module 7 unpacks the stored representation, the primary and residual address decoders access their codebook tables in parallel, and the retrieved coefficients are added to reconstruct the transformed vector. When residual correction is disabled, the residual-codebook lookup and addition are bypassed while the primary reconstruction path remains unchanged. Module

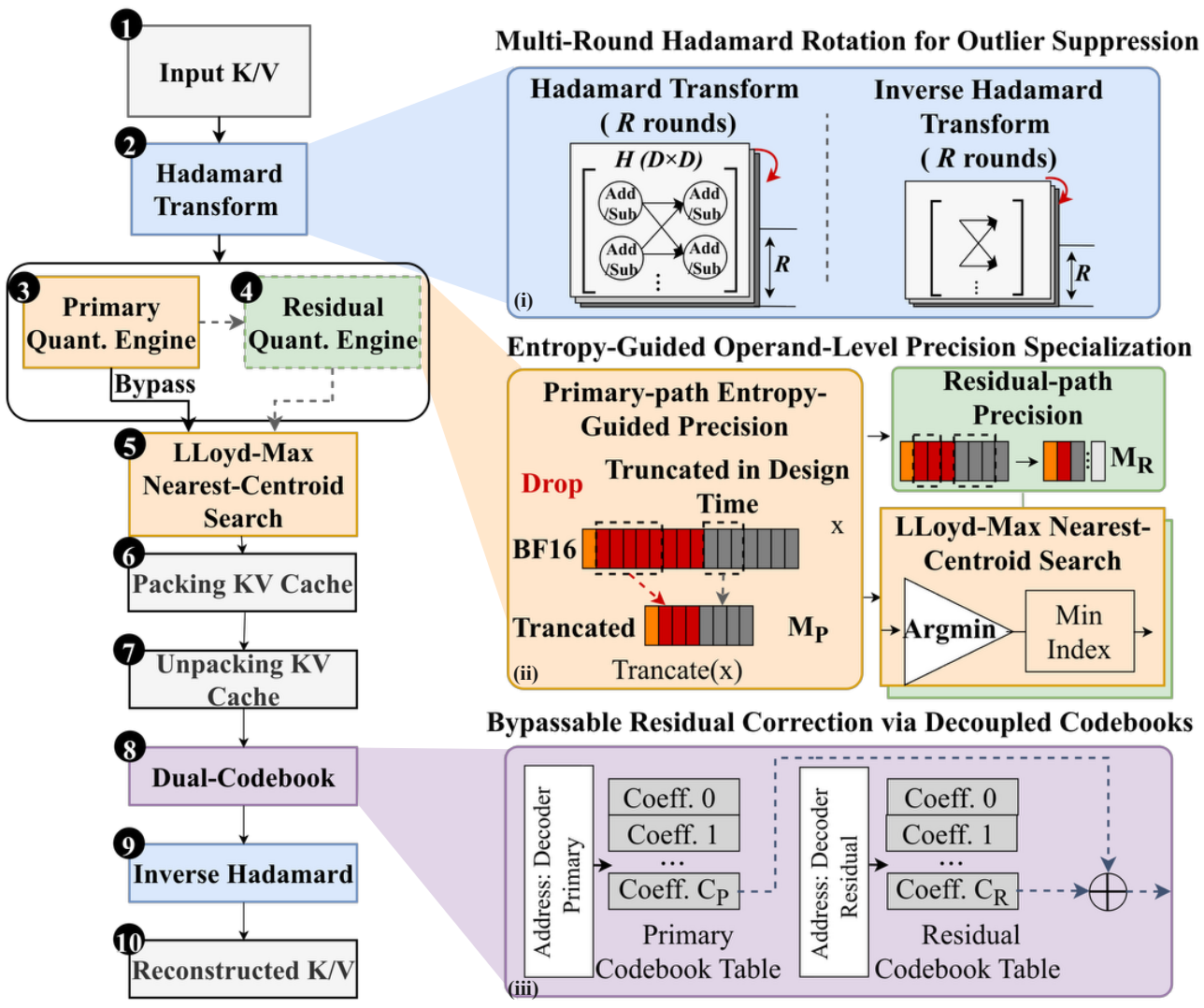

Fig. 5 LLM-Codec hardware architecture.

9 subsequently performs the inverse Hadamard rotations, and Module 10 outputs the reconstructed KV vectors.

## *C. Latency and Power Analysis*

**Latency Analysis.** We analyze how the design parameters determine the per-vector latency of the encoder and decoder. The encoder latency is formulated as: $L_{total} = L_H + L_{pre} + L_{Nor}(M_P) + L_{codebook,P} + L_{codebook,R} + L_{packing}$.

Each component is defined as:

- $L_H = R \times log_2(D)$ cycles, to perform $R$ rounds of transform rotations.
- $L_{pre} = log_2(D) + L_{Div}$ cycles, to determine the vector min/max and generate the scaling factor.
- $L_{Nor}(M_P) = 2M_P$ cycles, to normalize the operands using the retained $M_P$-bit mantissa precision.
- $L_{codebook,P} = \lceil 2^{C_P}/8 \rceil + 2$ cycles, to search the $2^{C_P}$ primary centroids.
- $L_{codebook,R} = \lceil 2^{C_R}/8 \rceil + 2$ cycles, to search the $2^{C_R}$ residual centroids.
- $L_{packing} = 1$ cycle, to pack the primary and residual indices.

Each Hadamard round contains $log_2(D)$butterfly stages. The preprocessing step includes the min/max comparison tree and division unit in fp16 precision, while normalization latency scales with mantissa width. The codebook engine evaluates eight centroids per cycle in parallel; therefore, larger $C_P$ and $C_R$ increase the number of search groups. The low-accuracy configuration $\{D, M_P, M_R, C_P, C_R\} = \{64, 3, 1, 3, 1\}$ requires 55 cycles (110 ns/vector), whereas the high-accuracy configuration $\{64, 7, 4, 6, 3\}$ requires 70 cycles (140 ns/vector). Residual quantization of vector N overlaps primary quantization of vector at $N + 1$ , preventing residual correction from stalling the primary path and enabling the V-cache path to bypass residual processing. The decoder latency is formulated as: $L_{decoder} = L_{unpack} + max(L_{LUT,P}, L_{LUT,R}) + L_{reconstruct} + R \times log_2(D)$ = 21 cycles = 42 ns/vector, when $\{D, M_P, M_R, C_P, C_R\} = \{64, 3, 1, 3, 1\}$.

TABLE I. LATENCY, AREA, AND POWER OF REPRESENTATIVE LLM-CODEC CONFIGURATIONS.

| Accuracy | {$M_P$, $M_R$, $C_P$, $C_R$} | Area ($mm^2$) | Power (mW) | Latency (ns) |
| --- | --- | --- | --- | --- |
| Low | {3, 1, 3, 1} | 0.2455 | 115.36 | 156 |
| Medium | {5, 2, 4, 2} | 0.6904 | 143.00 | 166 |
| High | {7, 4, 6, 3} | 0.8247 | 197.76 | 186 |

**Area and Power Analysis.** Hardware cost is governed by arithmetic width and codebook size. The randomized Hadamard butterfly replaces full-precision matrix-vector multiplication with sign inversion and addition/subtraction. Reducing $M_P$ *and* $M_R$ narrows subtractors and multipliers used for normalization and centroid-distance computation, as well as the registers storing intermediate operands and residuals. In contrast, increasing $C_P$ and $C_R$ adds centroid storage and minimum-distance comparison logic. As summarized in Table I, increasing $\{M_P, M_R, C_P, C_R\}$ from $\{3, 1, 3, 1\}$ to $\{7, 4, 6, 3\}$ increases the total area from 0.2455 to 0.8247 $mm^2$ and power from 115.36 to 197.76 mW due to the wider arithmetic datapaths, larger codebooks, and longer processing latency. The complete accuracy-energy analysis and final configuration selection are presented in the experimental results section.

# V. EXPERIMENTAL RESULTS

## A. Experimental Setup

We evaluate the proposed LLM-Codec on Qwen3.5-27B [4] and Llama3.1-8B [47] using MiniLongBench [48], which covers six categories of long-context workloads, including single and multiple document question answering, summarization, few-shot learning, code completion, and synthetic tasks. Representative key and value tensors are collected from different transformer layers during inference and divided into vectors of 64 elements for quantization error evaluation and design space exploration. We implement the proposed LLM-Codec as a plug-and-play RTL IP in Verilog HDL and synthesize it using Synopsys Design Compiler with *compile_ultra*, targeting GF 22 nm CMOS technology at 500 MHz clock frequency. Area, power, and timing are obtained from synthesis reports for designs that satisfy the timing constraint. For system evaluation, we extend NeuSim [49] to support both TPU and GPU platforms and incorporate the measured codec latency, energy, and bandwidth characteristics into the inference simulation without modifying the host compute engines.

## B. LLM-Codec: Latency, Area, and Power Results

To quantify the area impact of the design variables in the stacked randomized Hadamard transform and quantization datapath, we separately evaluate the number of Hadamard rounds and the retained mantissa precision. As shown in Fig. 6(a), replacing the dense BF16 rotation, which occupies 317.1 $\times 10^3$ $\mu m^2$, with a three round Hadamard transform reduces the area to 55.4 $\times 10^3$ $\mu m^2$, corresponding to an 82.5% reduction. Fewer rounds cause substantially larger quantization errors, whereas four and five rounds provide limited accuracy improvement with considerable area and latency overhead. Fig. 6(b) shows that reducing the mantissa width from seven to three bits decreases the multiplier area from 11,251 to 4,275 $\mu m^2$, corresponding to a 62.0% reduction in arithmetic area.

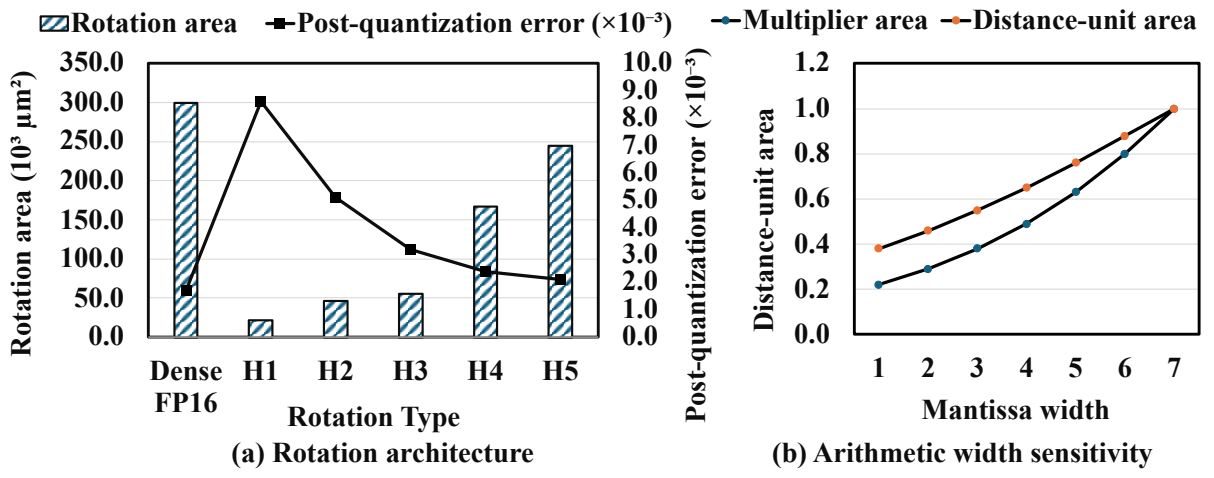

Fig. 6 Hardware-error trade-offs of LLM-Codec: (a) rotation area and vector-level NMSE across rotation designs; (b) arithmetic-unit area across mantissa widths.

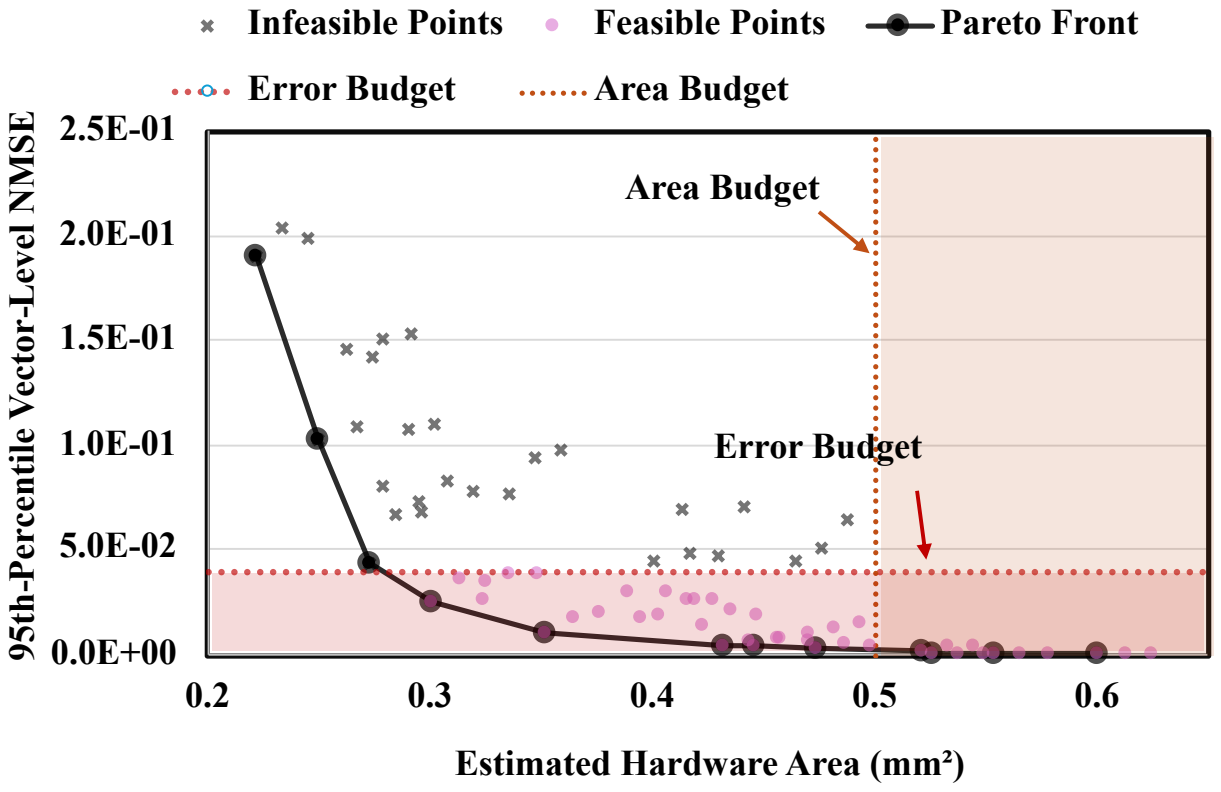

Fig. 7 Hardware-error design-space exploration of LLM-Codec.

## C. Design-Space Exploration

Fig. 7 presents the Pareto configurations obtained by combining the estimated hardware area with the 95th-percentile vector-level quantization error. We first remove configurations whose error exceeds the accuracy bound of $\varepsilon = 4 \times 10^{-2}$. Among the remaining configurations, design $\theta_i$ dominates $\theta_j$ if it does not increase area and error, while having at least one metric strictly smaller. After removing all dominated designs, the area bound $A_{max}$ is determined at the onset of the diminishing return region, beyond which additional area provides only marginal error reduction. Based on this criterion, we select the medium configuration $\{M_P, M_R, C_P, C_R\} = \{5, 2, 4, 2\}$, located near the knee of the Pareto front, for the subsequent system-level evaluation of model accuracy, KV cache traffic, latency, and energy.

## D. End-to-End LLM Evaluation

Table II summarizes the key specifications of the TPU v4 and NVIDIA H100 SXM platforms and corresponding LLM-Codec deployment configurations. To sustain the effective KV output bandwidth, TPU v4 and NVIDIA H100 SXM require 19 and 42 LLM-Codec instances, which occupy 13.12 and 29.0 $mm^2$, respectively. This instance-level integration allows the LLM-Codec to match the KV cache throughput of each platform despite having different bandwidths and operating frequencies. Fig. 8 reports inference latency (time/token) for (a) unquantized GPU, (b) GPU quantization with kernel fusion, (c) the proposed LLM-Codec on GPU and

TABLE II. HARDWARE SPECIFICATION FOR LLM-CODEC ON TPU/GPU WITH $\{M_P, M_R, C_P, C_R\} = \{5, 2, 4, 2\}$.

| Parameter | TPU v4 | GPU H100 |
| --- | --- | --- |
| Host frequency (GHz) | 1.05 | 1.83 |
| HBM bandwidth (GB/s) | 1,200 | 2,680 |
| KV output rate (scalars/cycle) | 571.43 | 732.24 |
| LLM-Codec instances | 19 | 42 |
| Codec cluster area ($mm^2$) | 13.1176 | 28.9968 |
| Total chip area ($mm^2$) | / | 814 |
| Area Overhead | / | 3.56% |

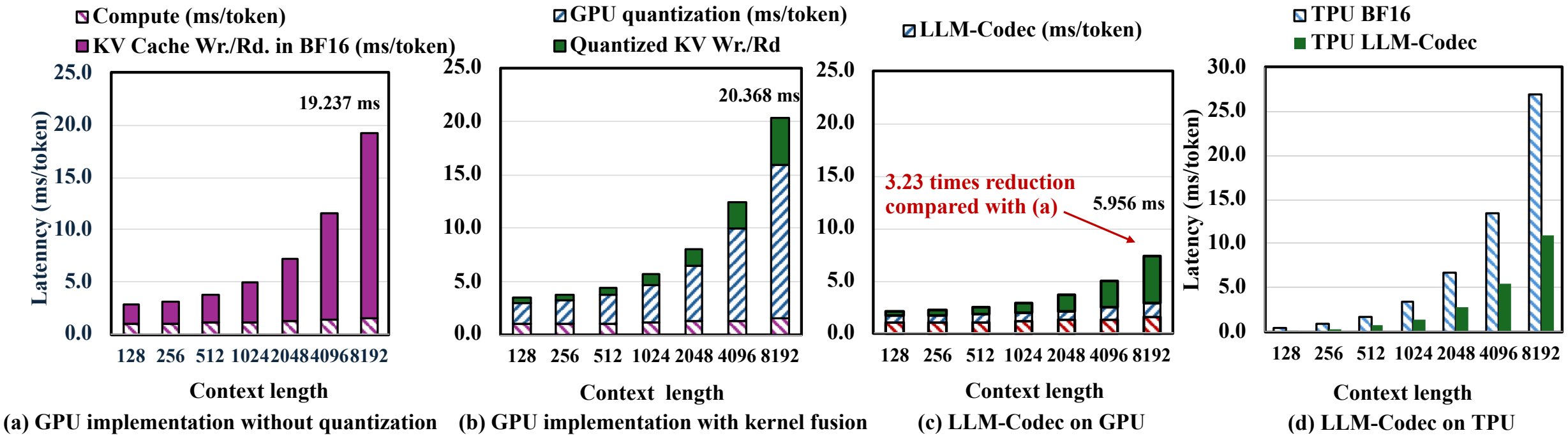

Fig. 8 Decode latency per token on NVIDIA H100 SXM and TPU v4: (a) BF16 inference without KV cache quantization, (b) GPU quantization with kernel fusion (c) the proposed LLM-Codec hardware, and (d) TPU v4 BF16 baseline and LLM-Codec.

TABLE III. ERROR COMPARISON (MEAN ± STD) FOR DIFFERENT KV CACHE QUANTIZATION BITS.

| Model | KV Bits | TurboQuant | LLM-Codec |
| --- | --- | --- | --- |
| Llama3.1-8B | 3 | 49.67 ± 0.31 | 49.55 ± 0.38 |
| Llama3.1-8B | 4 | 49.98 ± 0.18 | 49.91 ± 0.21 |
| Llama3.1-8B | 5 | 50.12 ± 0.15 | 50.04 ± 0.17 |
| Qwen3.5-27B | 3 | 50.87 ± 0.29 | 50.74 ± 0.34 |
| Qwen3.5-27B | 4 | 51.19 ± 0.16 | 51.11 ± 0.19 |
| Qwen3.5-27B | 5 | 51.31 ± 0.13 | 51.26 ± 0.15 |

(d) the proposed LLM-Codec on TPU from 128 to 8,192 tokens. The benefit of LLM-Codec increases with sequence length as KV cache traffic becomes progressively more pronounced. Specifically, at 8,192 tokens, LLM-Codec reduces the decode latency to 5.956 ms/token, achieving speedups of 3.23× over the unquantized GPU baseline and 3.42× over the kernel-fused GPU quantization. Beyond the 2.67× reduction from 6-bit KV storage, the reduced KV traffic allows the inference pipeline to overlap computation with communication, hiding the communication bottleneck and further raising throughput. On TPU v4, LLM-Codec reduces the decoding phase latency from 26.5 to 10.8 ms/token at 8,192 tokens, achieving a 2.46× speedup over BF16.

### *E. End-to-End Energy Evaluation*

Fig. 9 reports the end-to-end energy per generated token, including compute, KV cache communication, on-chip SRAM and system overhead, and LLM-Codec overhead. The BF16 baseline consumes 3.88 J/token on TPU v4 and 2.51 J/token on NVIDIA H100 SXM. The low-, medium-, and high- accuracy configurations reduce the energy to 1.66, 2.07, and 2.64 J/token on TPU v4 and to 0.89, 1.13, and 1.61 J/token on H100, respectively. These results correspond to energy reductions of 57.2%, 46.6%, and 32.0% on TPU v4 and 64.7%, 55.0%, and 36.0% on H100. The low accuracy configuration provides the highest compression ratio and therefore minimizes KV communication and on-chip memory access energy. Although the LLM-Codec energy reaches 8.31 mJ/token on TPU v4 and 4.75 mJ/token on GPU H100, as highlighted in the inset, it accounts for only 0.3% of the total energy on each platform and remains negligible relative to the system-level energy savings.

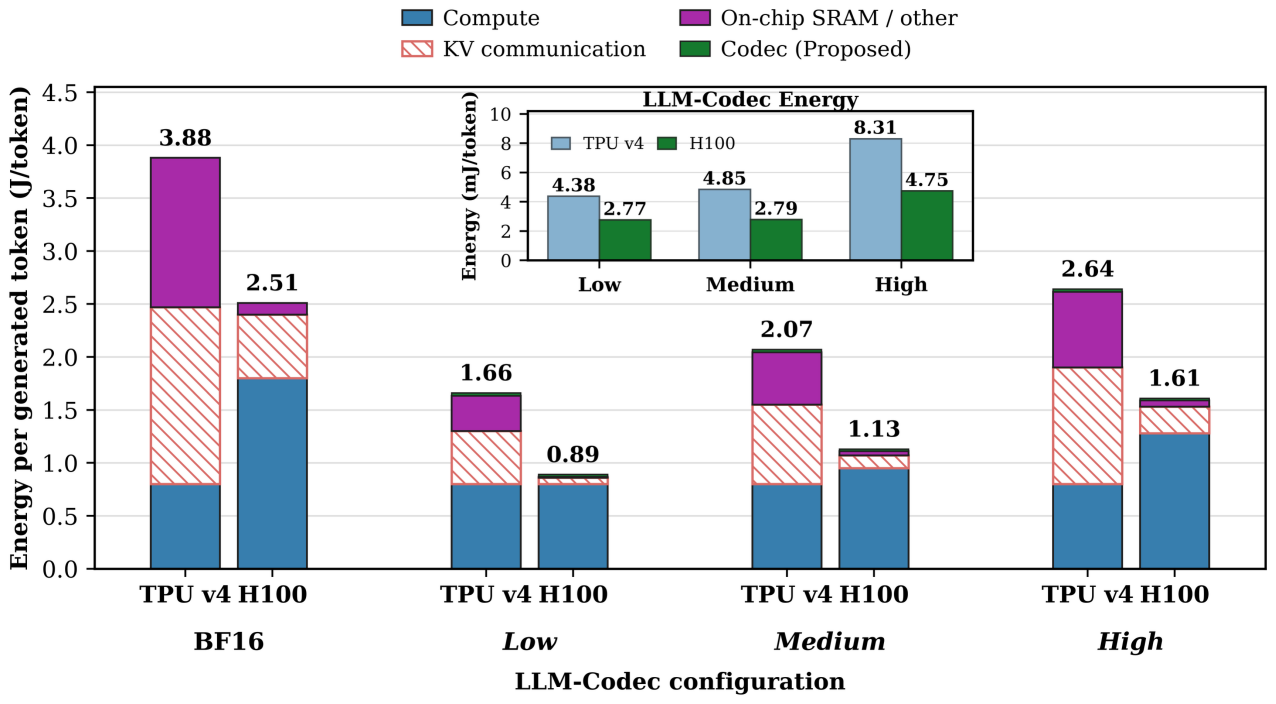

Fig. 9 End-to-end energy breakdown of the BF16 baseline and three LLM-Codec configurations for Qwen3.5-27B with the 8K context length. The inset enlarges the LLM-Codec energy contribution.

### *F. Accuracy Evaluation*

Table III compares the end-to-end accuracy of LLM-Codec with respect to TurboQuant under 3, 4, and 5-bit KV cache quantization accuracy is reported as the average task accuracy across six MiniLongBench tasks. Increasing the KV cache precision consistently improves accuracy for both Llama-3.1-8B and Qwen3.5-27B. Across all settings, LLM-Codec incurs negligible accuracy loss (an average drop of 0.09) relative to TurboQuant.

Overall, LLM-Codec provides a configurable, plug-and-play RTL architecture for integration into TPU/GPU memory hierarchies, enabling a tunable trade-off among model accuracy, hardware cost, and system energy efficiency. Across the evaluated configurations, it reduces energy by 32.0%-57.2% on TPU v4 and 36.0%-64.7% on H100 over the BF16 baseline, while limiting the absolute MiniLongBench accuracy drop to 0.05–0.13 relative to TurboQuant. The selected medium configuration achieves a 3.23× decode speedup and a 46.6% energy reduction with an absolute accuracy drop of only 0.07-0.08.

## VI. CONCLUSION

This paper presents LLM-Codec, a dedicated hardware IP for KV cache quantization that reduces data movement in long-context LLM inference. We present an energy-aware design-space exploration across rotation, arithmetic-precision, and codebook parameters, systematically eliminating infeasible and Pareto-dominated configurations and fixing the selected parameters at design time. The resulting design, selected from the Pareto frontier, is synthesized in GF 22 nm and operates at 500 MHz, achieving an area of 0.6904 $mm^2$ and a power consumption of 143 mW. System-level evaluation demonstrates that LLM-Codec achieves up to 3.23× decode speedup and 55.0% energy reduction over BF16 on NVIDIA H100 SXM. It also achieves up to 2.46× speedup and 46.6% energy reduction compared to TPU v4, while incurring only a 0.07-0.08 absolute drop in MiniLongBench accuracy relative to TurboQuant. These results demonstrate that LLM-Codec provides an effective hardware-software co-design approach to reduce the memory and data-movement bottlenecks of long-context LLM inference without sacrificing accuracy.